# Geometrically robust polarization-tunable high-*Q* metasurfaces

**Jiaju Wu**[1, *]**, Chaoyang Wang**[2, *]**, Xin Qi**[3]**, Feng Wu**[4]**, Lipeng Wan**[1]**, Weiming Deng**[1]**, Wenxing Liu**[1]**, Kang Zhou**[2]**, Fei Ding**[2]**, and Tianbao Yu**[1, *]

[1] School of Physics and Materials Science & Jiangxi Provincial Key Laboratory of Photodetectors, Nanchang University, Nanchang 330031, China

[2] Eastern Institute of Technology, Ningbo 315200, China

[3] MOE Key Laboratory of Advanced Micro-Structured Materials, School of Physics Science and Engineering Tongji University, Shanghai 200092, China

[4] School of Physics and Optoelectronic Engineering, Guangdong Polytechnic Normal University, Guangzhou 510665, China

*wujiaju@ncu.edu.cn;

*cywang@eitech.edu.cn;

*yutianbao@ncu.edu.cn

## Abstract

Polarization-reconfigurable optical resonators, with high quality ($Q$) factors, are highly desirable for advanced photonic applications. Achieving robustness against inevitable fabrication imperfections while decoupling resonance properties from polarization engineering remains challenging. Here metasurfaces based on spatial energy decoupling are proposed, comprising a waveguide layer and a meta-atom layer, to enable the simultaneous realization of geometrically robust, polarization-tunable high-$Q$ guided-mode (GM) resonances and quasi-bound states in the continuum (quasi-BICs).

Leveraging spatial energy decoupling, such metasurfaces sustain high $Q$-factors and exhibit stable resonance wavelengths under the investigated geometric perturbations. By tailoring the geometry of meta-atoms, full-Poincaré-sphere far-field polarization engineering is achieved while maintaining $Q$-factors. Our results offer a route for robust resonance and polarization engineering in next-generation integrated nanophotonic devices.

## Introduction

High-quality-factor (high-$Q$) optical resonators with tunable polarization states play an important role in modern nanophotonics, enabling strong light confinement. Such strong light-matter interactions enable diverse applications, including ultrasensitive sensing and molecular spectroscopy, [1-5] low-threshold lasing, [6-10] and enhanced nonlinear frequency conversion. [11-16] However, achieving simultaneous control over both the $Q$-factor and polarization state remains a formidable challenge. [17, 18] Owing to the intrinsic coupling between these two degrees of freedom through the real-space geometry of nanostructures, high-$Q$ resonances with tailored polarization can be sensitive to fabrication imperfections. [19]

To date, guided-mode resonances (GMRs) [20-23] and quasi-bound states in the continuum (quasi-BICs) [24-28] have emerged as leading platforms for realizing ultrahigh-$Q$ resonances with tunable polarization. Radiative loss is suppressed by weak coupling to the radiation continuum—through symmetry protection or destructive interference in a quasi-BIC, [17, 24, 29] and through weak radiative coupling in a conventional GMR. [20] Conventional GMRs and quasi-BIC configurations enable polarization-selective resonances [18, 30-32] and wavefront control. [33, 34] In practice, however, additional loss channels broaden the resonance linewidth, causing the $Q$-factor to fall below theoretical predictions and perturbing the far-field polarization state. [19, 35-38] This discrepancy can arise from the strong sensitivity of these resonances to fabrication-induced imperfections, which introduce unintended scattering pathways and degrade the $Q$-factor. Even state-of-the-art nanofabrication introduces surface scattering sources, such as sidewall roughness, edge irregularities, and layer non-uniformities. [19, 31, 39, 40] When these imperfections overlap with regions of strong field enhancement, they can cause energy leakage into free space and limit the achievable $Q$-factor.

To extend the high-$Q$ region in momentum space and reduce the fabrication sensitivity of high-$Q$ resonances, merged BICs, [41-43] degenerate BIC-Fano dual modes, [44-46] and Brillouin-zone folding [45] have been proposed. Yet, merged BICs require tuning the dispersion and the positions of the BICs in momentum space, whereas BIC-Fano configurations depend on delicate interference conditions that can be sensitive to geometric deviations. [17, 46, 48] Consequently, the $Q$-factor and polarization tunability often remain coupled through real-space geometry, introducing a trade-off between performance and fabrication tolerance. This trade-off defines a key challenge in nanophotonic resonator design: how to achieve high-$Q$ resonances that are simultaneously robust against fabrication imperfections and capable of arbitrary polarization control across the full Poincaré sphere. [49-52] Existing approaches often involve trade-offs between $Q$-factors and polarization flexibility [18, 49, 50] or require demanding fabrication precision and restrictive geometric constraints. [17, 41] An approach that decouples resonance and polarization engineering while reducing the sensitivity of the $Q$-factor to geometric variations therefore remains highly desirable.

Here we propose and numerically demonstrate a metasurface based on spatial energy decoupling to achieve this long-standing challenge. By integrating a waveguide layer with diverse meta-atoms, the resonant energy is predominantly confined within the waveguide, while the periodic meta-atom array controls radiative coupling. This momentum-space protection yields high-$Q$ GM resonance and quasi-BICs with reduced sensitivity to meta-atom geometric variations. Meanwhile, tailoring the meta-atom geometry enables full-Poincaré-sphere far-field polarization engineering while maintaining high $Q$-factors. These results offer a route to practical high-$Q$ metasurfaces, paving the way for next-generation chiral optics, ultrasensitive on-chip biosensing, and high-density optical communication networks.

## Design and principles

Prior to elaborating the design mechanism of the geometrically robust, polarization-tunable guided-mode resonance with ultrahigh $Q$-factor, we first analyze the resonance mechanism of conventional metasurfaces. Traditional all-dielectric metasurfaces are typically constructed by periodically or aperiodically arranging high-refractive-index meta-atoms that support Mie resonances on a low-refractive-index dielectric substrate or waveguide layer. [29, 53] Their electromagnetic field distributions (illustrated by the colored arrows) are predominantly localized within the high-refractive-index meta-atom layer, as shown in the upper panel of **Figure 1(a)**. Variations in the geometric parameters of meta-atoms will modify the eigen-fields of the structure, consequently altering the resonance frequency, $Q$-factor, and far-field polarization state of the eigenmodes supported by the metasurface, [17, 38] as depicted in the lower panel of Figure 1(a). Here, the color scale within the band denotes the $Q$-factor, from maximum (red) to minimum (white). Generally, unavoidable fabrication errors will induce geometric distortions of meta-atoms, which in turn degrade the performance of metasurface devices designed based on these meta-atoms. Therefore, it is of critical significance to develop a metasurface with geometric robustness, stable $Q$-factor, and polarization tunability.

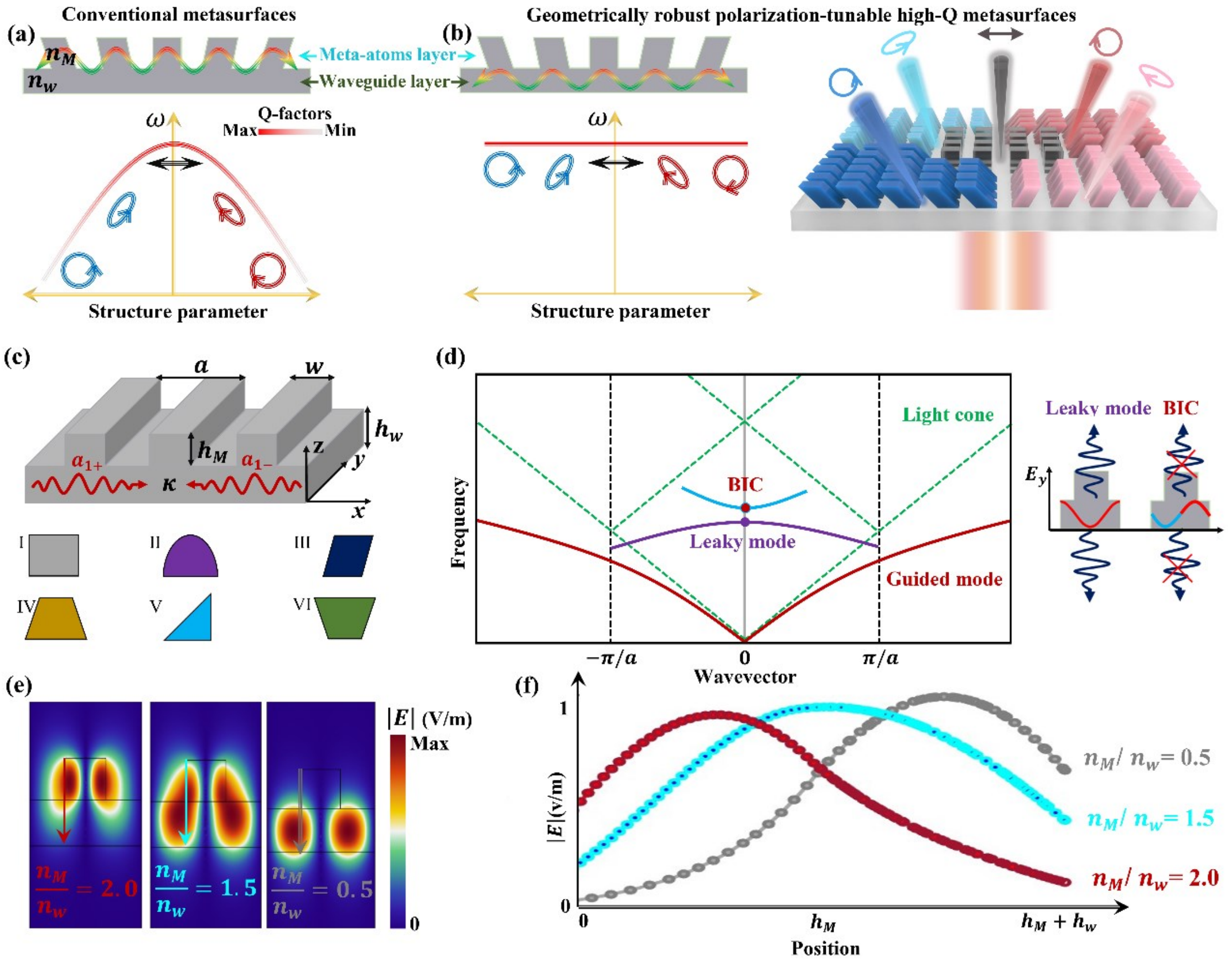

**Figure 1.** Schematic of electromagnetic fields and the variation of frequency, *Q*-factor and polarization with structural parameters in the conventional metasurface (a) and geometrically robust polarization-tunable high-*Q* metasurfaces (b). (c) An example of metasurface consists of meta-atom layer with different shapes and waveguide layer. (d) The corresponding band diagram and the characteristics of the eigenmodes. The electric field distribution of the eigenmode within the unit cell (e) and the variation with spatial position (f) for different values of $n_M/n_W$ (0.5, 1.5, and 2.0).

**Figure 1(b)** presents the schematic principle of the proposed metasurface. Leveraging spatial energy decoupling, we confine the electromagnetic field of the system almost entirely within the waveguide layer. Under the topological protection in the Brillouin zone, variations in the geometric shape of meta-atoms barely affect the resonance wavelength and Q-factor of the guided-mode resonance. Furthermore, by modulating the geometric morphology of meta-atoms, the reconstruction of the far-field polarization state can be realized while maintaining a high Q-factor, as shown in the right of Figure 1(b). To further clarify the physical design principle of geometric robustness, **Figure 1(c)** illustrates the simplest one-dimensional metasurfaces consisting of a meta-atom layer and a waveguide layer. The fundamental mechanism originates from the periodic coupling ($\kappa$) between counter-propagating guided waves ($\alpha_{1+}$ and $\alpha_{1-}$). Here the shapes of the meta-atoms in the upper layer can be arbitrarily engineered, as demonstrated by configurations I to VI. The band diagram of the structure is plotted in the left of **Figure 1(d)**, with the discussion focused on the low-order regime. After introducing periodic meta-atoms into the waveguide layer, the dispersion of the guided mode (red solid line) folds at the Brillouin zone boundary. The coupling between the forward-propagating wave and the backward-propagating wave gives rise to a leaky mode with a symmetric field distribution and an antisymmetric bound state in the continuum (BIC), [25, 26] as shown in the right of Fig. 1(d). In general, introducing structural asymmetry to access the quasi-BIC involves etching the meta-atoms, which disrupts the strong-field regions and dramatically degrades the $Q$-factor via uncontrollable scattering. [17, 19] In our architecture, the ultrahigh-$Q$ mode and the lossy leaky mode are hybridized. Crucially, the electromagnetic energy of the high-$Q$ state is predominantly confined within the unetched lower waveguide, leaving only a weak, evanescent tail in the upper meta-atom layer.

To reveal this point, **Figure 1(e)** further depicts the evolution of the electric field distribution within the unit cell as a function of the refractive index ratio between the meta-atom layer and the waveguide layer. It can be observed that as the refractive index ratio decreases, the field distribution inside the structure gradually transfers from the meta-atom layer to the waveguide layer. **Figure 1(f)** further presents the electric field profiles of the eigenmodes in the unit cell along a specific direction [indicated by the arrow in Figure 1(e)]. As the refractive index ratio between the meta-atom layer and the waveguide layer decreases, the proportion of the electric field residing in the meta-atom layer progressively declines. This decoupling strategy for the spatial field distribution effectively suppresses the unnecessary coupling of the radiation channels.

Such ultrahigh-*Q* performance is not tied to a specific delicate geometry, but rather to the spatial decoupling of the mode profile. After the field of the structure is localized in the waveguide layer, geometric variations of the meta-atoms exert negligible influence on the eigen-field of the system. [31] Compared with the fabrication of meta-atoms, the thickness of the waveguide layer can be precisely controlled. As a result, the proposed guided-mode resonance exhibits geometric robustness, where its resonance wavelength and *Q*-factor are highly insensitive to the geometric parameters of meta-atoms. The following sections demonstrate the metasurface with robust resonance wavelength and quality factor, as well as the polarization-tunable metasurface with a stable *Q*-factor.

## Results

To elucidate the physical mechanism of the ultrahigh-*Q* resonance, we calculate the three-dimensional optical band structure of the metasurface in momentum space, as shown in **Figure 2(a)**. Figure 1(c) shows the corresponding schematic of the proposed metasurface in which the meta-atom layer consists of infinitely long bars with height of $h_M = a/2$ and a width of $w = 0.3a$, where $a = 560$ nm is the lattice constant. The thickness of the waveguide layer is $h_w = 0.54a$. The materials of the meta-atom layer and the waveguide layer are silicon dioxide and silicon respectively, so that the periodic modulation acts as a weak perturbation on the high-index waveguide. Here, the silicon dioxide substrate is omitted in the schematic for clarity. The dispersion surfaces reveal the coexistence of two distinct bands. The normalized $E_y$ field profiles (inset) confirm their contrasting modal symmetries, where the band at the longer wavelength corresponds to a leaky guided mode (GM) featuring an even-parity field distribution (strong radiative coupling), while the band at the shorter wavelength hosts a state with odd parity. This inherent anti-symmetry strictly forbids out-of-plane radiation at the center of the Brillouin zone ($\Gamma$ point), forming a symmetry-protected BIC. [25, 26]

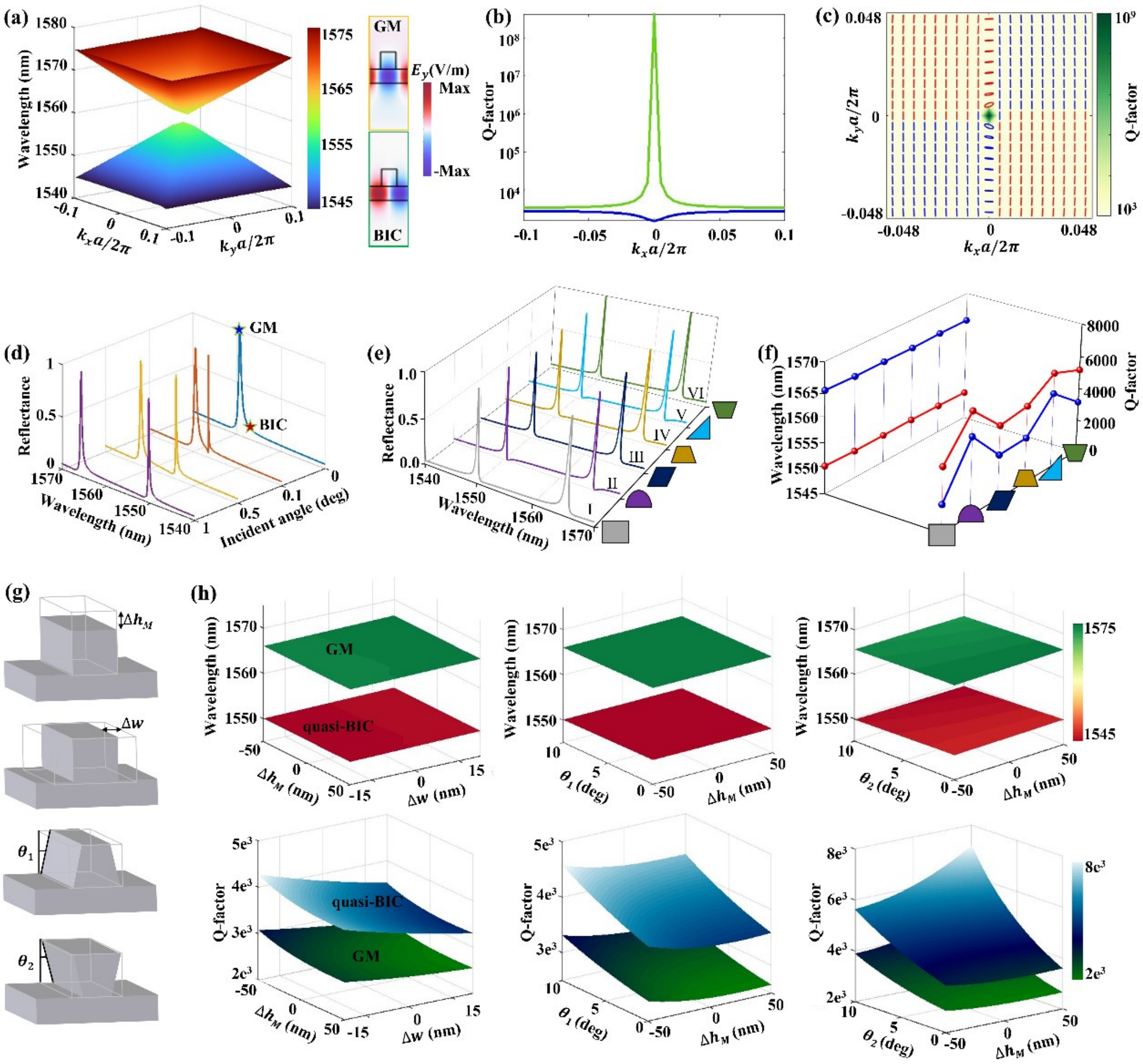

**Figure 2.** (a) Calculated three-dimensional band structure in momentum space. The inset displays the contrasting normalized $E_y$ field distributions (even vs. odd parity) for both modes. (b) Corresponding Q-factor dispersion along the Γ-X direction. (c) Brillouin zone map of the Q-factor overlaid with far-field polarization ellipses. (d) Angular-dependent reflectance spectra. (e) Reflection spectra of the structure under six different meta-atom configurations at $\theta_i = 1°$. (f) Corresponding the resonance wavelengths and *Q*-factors across six meta-atom configurations. (g) Schematic of the structure under different parameter perturbations in meta-atom layer. (h) Band structures and *Q*-factors under different structural parameters and various degrees of fabrication perturbations for perturbations of $\Delta h_M$, $\Delta w$, $\theta_1$ and $\theta_2$, respectively.

This striking contrast in radiative behavior is quantitatively verified by the *Q*-

factor dispersion along the Γ-X direction, as shown in **Figure 2(b)**. The GM exhibits a consistently low *Q*-factor (blue curve) due to its strong coupling to the free-space continuum. [20] Conversely, the BIC branch (green curve) exhibits a diverging *Q*-factor that sharply peaks exceeding $10^8$ precisely at normal incidence (Γ point), validating its non-radiative nature. The topological nature of this singular state is further mapped in **Figure 2(c)**. The overlaid far-field polarization states in the momentum space reveal a clear vortex structure centering at the Γ point. This polarization singularity (marked by the black cross), coinciding perfectly with the *Q*-factor divergence, acts as a topological defect, [26] providing robust physical evidence that the ultrahigh-*Q* mode originates from a symmetry-protected BIC. Practically, when the incidence angle is perturbed, this ideal BIC evolves into an excitable quasi-BIC. [17] As depicted in the angular-dependent reflectance spectra (**Figure 2d**), displacing from normal incidence (0°) to oblique angles breaks the out-of-plane symmetry protection. Consequently, the initially "invisible" BIC (red star) manifests as a sharp, high-*Q* Fano resonance [23] whose linewidth gradually broadens as the incident angle increases, transitioning into a radiative leaky mode. Meanwhile, the intrinsic GM (blue star) maintains a broad linewidth across all angles. Collectively, these findings unambiguously confirm that the exceptional spectral selectivity of our metasurface stems from the excitation of a quasi-BIC, clearly distinguishing it from conventional, lossy guided-mode resonances.

To demonstrate the excellent geometric robustness and stable *Q*-factor performance of the designed metasurface, we calculate the reflection spectra of the structure under six different meta-atom configurations at $\theta_i = 1°$, as depicted in Figure 2(e). The specific structural parameters and numerical calculation methods are detailed in **Supplementary Note 1.** It can be observed that the reflection spectral profiles of the structures composed of distinct meta-atoms exhibit excellent robustness. **Figure 2(f)** further quantitatively presents the resonance wavelengths and corresponding *Q*-factors across all six meta-atom configurations. The results show that both the resonance wavelengths and *Q*-factors of the GM resonance and quasi-BIC exhibit remarkable robustness against these configuration variations. To further verify the ultrahigh robustness of the proposed metasurface, we systematically investigate the band structures and $Q$-factors under different structural parameters and various degrees of fabrication perturbations, The four perturbation types considered are defined in **Figure 2(g)**, and the resulting band structures and $Q$-factors are as illustrated in **Figure 2(h)**. It is observed that across all tested parameter variations and perturbation levels, the resonance wavelengths of the GM mode and quasi-BIC remain nearly unchanged, while their $Q$-factors are consistently maintained on the same order of magnitude of $\sim 10^3$. Furthermore, the $Q$-factor of the designed metasurface can be flexibly tuned by adjusting the incident angle [**See Supplementary Note 2]**. Moreover, the spectral performance of the structure under two different types and degrees of structural damage for the same type of meta-atom is shown in **Supplementary Note 3**. Modulated by the topological protection of the Brillouin zone and spatial decoupling of the mode profile, the metasurfaces composed of distinct meta-atom configurations exhibit exceptional robustness in their spectral performance under perturbations of varying degrees.

To illustrate the exceptional robustness of the proposed metasurface, we first present the reflection spectra and electric field distribution profiles of the structure under different parameter perturbations, as depicted in **Figures 3(a)–3(d)**. It can be observed that when the height deviation $\Delta h_M$ of the meta-atom layer varies from -50 nm to 50 nm, the width deviation $\Delta w$ varies from -15 nm to 15 nm, and the upper and lower chamfer angles vary from 0° to 10°, the resonant wavelengths of the quasi-BIC and GM resonance remain stably around 1550 nm and 1565 nm, respectively. Furthermore, at the resonant wavelengths corresponding to the quasi-BIC and GMR, the internal electric field intensities of the structure are consistently maintained at approximately $1 \times 10^8$ ($V/m$) and $8 \times 10^8$ ($V/m$). The stability of the internal electric field intensity under diverse parameter perturbations is a critical factor underlying the robust performance of the metasurface. To rigorously validate our core hypothesis of spatial decoupling, we quantitatively evaluate the electromagnetic energy distribution within the metasurface. The fundamental premise of our geometry-robust design dictates that the ultrahigh-$Q$ mode must be isolated from the patterned interfaces. To this end, we define the energy confinement factor, $\eta$, as the ratio of the electric field energy confined within a specific constituent layer ($V_i$) to the total optical energy of the unit cell ($V_{\text{total}}$): [54, 55]

$$\eta = \frac{\iiint_{V_i} \varepsilon(\boldsymbol{r})|\boldsymbol{E}(\boldsymbol{r})|^2 \, \mathrm{d}V}{\iiint_{V_{\text{total}}} \varepsilon(\boldsymbol{r})|\boldsymbol{E}(\boldsymbol{r})|^2{}_{\text{unit}} \mathrm{d}V} , \tag{1}$$

where $V_i$ denotes the volume of the waveguide layer or the meta-atom layer, $\varepsilon(\boldsymbol{r})$ represents the local dielectric permittivity, and $\boldsymbol{E}(\boldsymbol{r})$ is the electric field vector.

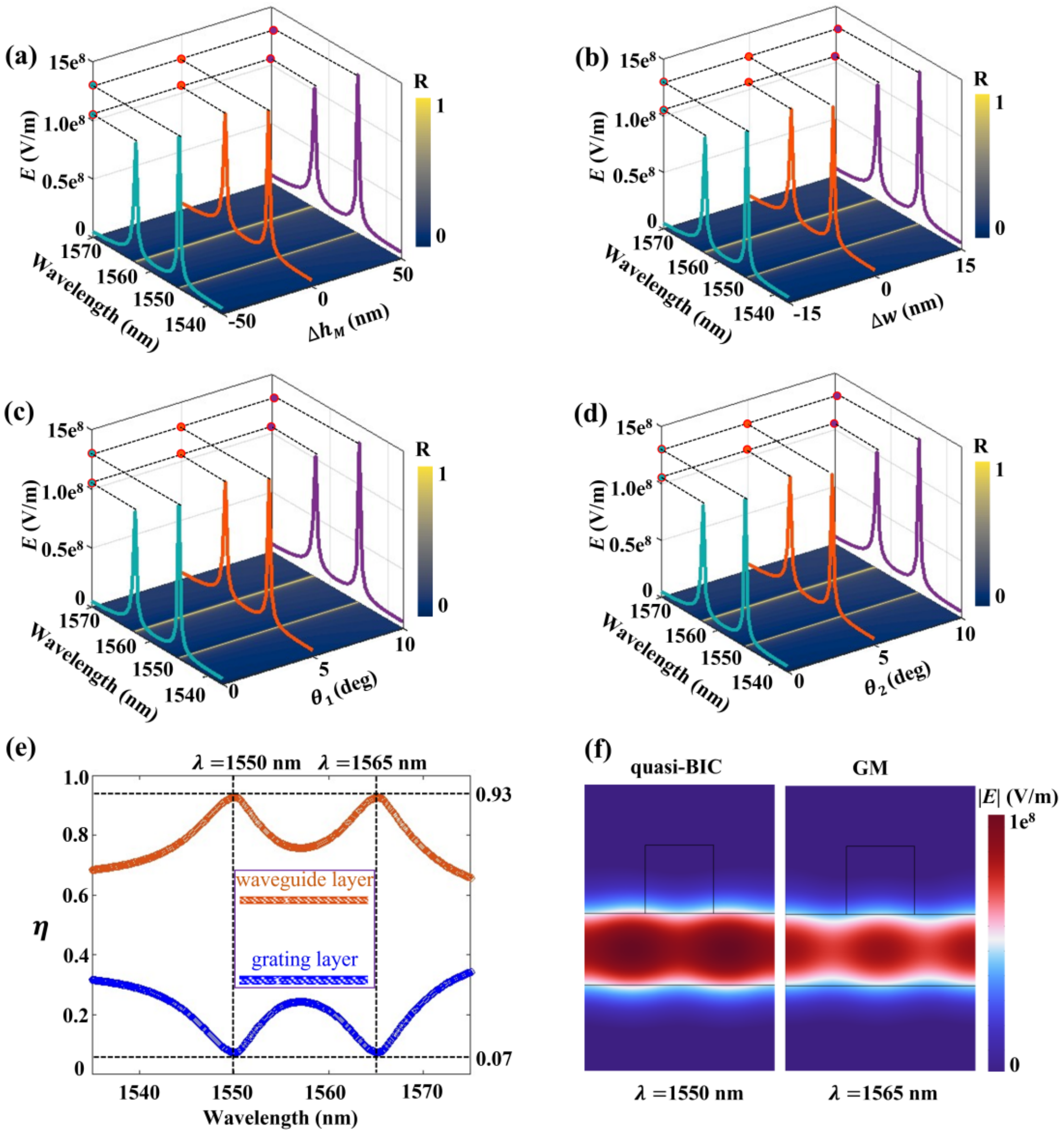

**Figure 3.** Reflection spectra and electric field distribution profiles of the structure under (a) thickness perturbation ($\Delta h_M$), (b) width perturbation ($\Delta w$), (c) upper corner ($\theta_1$) and (d) lower corner ($\theta_2$) perturbation. (e) Wavelength-dependent energy confinement factor ($\eta$)，orange and blue curves correspond to the waveguide and meta-atom layers, respectively. (f) Cross-sectional electric field distributions for the quasi-BIC (1550 nm) and GM (1565 nm).

The spectral evaluation of $\eta$ provides compelling evidence for this extreme spatial decoupling, as shown in **Figure 3(e)**. At the target resonant wavelengths for both the quasi-BIC (1550 nm) and the GM (1565 nm), most of the electromagnetic energy (> 90%) is tightly confined within the unetched high-index waveguide slab. Conversely, the top patterned meta-atom layer hosts a negligible fraction (< 10%) of the modal energy. The cross-sectional electric field ($|E|$) profiles visually corroborate this profound energy disparity, as shown in **Figure 3(f)**. The intense resonant hotspots are entirely encapsulated within the continuous waveguide core, while the patterned grating merely experiences a weak, evanescent tail of the optical field. This extreme spatial energy dichotomy is the physical cornerstone of our platform. Because the meta-atom layer acts exclusively as a weak optical perturbation rather than the primary resonant cavity, the intrinsic radiative properties of the quasi-BIC become highly insensitive to the specific geometry of the top layer. Consequently, introducing structural asymmetries—or encountering realistic fabrication imperfections—within this weak-field region barely disrupts the overall energy confinement. This selective perturbation mechanism explicitly breaks the conventional trade-off between mode confinement and surface scattering, offering a highly robust and scalable route for practical nanophotonic applications.

Transitioning from two-dimensional (2D) to three-dimensional (3D) metasurfaces is a critical step toward enhancing design flexibility and polarization control in practical nanophotonics. However, introducing 3D features inherently multiplies the degrees of freedom for fabrication errors. To evaluate the geometric robustness of our decoupled architecture, we systematically investigate how the ultrahigh-$Q$ resonances respond to complex, multi-dimensional structural deformations in the 3D regime.

**Figure 4** investigates the optical responses of the system consisting of meta-atoms layer with different unit-cell geometries and waveguide layer. As illustrated in **Figure 4(a)**, the high-$Q$ resonances arise from the coupling ($\kappa$) between forward- and backward-propagating modes ($\alpha_{1+}$ and $\alpha_{1-}$) within the continuous waveguide layer. As an example, the meta-atom is chosen as a cube, which is periodically arranged on the waveguide layer with a thickness of $h_w = 0.4a$, with the side length and height of each cube denoted as $l = 0.45a$ and $h_M = 0.45a$, where $a = 550$ nm is the lattice constant. Note that the silicon dioxide substrate is omitted in the schematic for clarity. The materials of the meta-atom layer and the waveguide layer are silicon dioxide and silicon respectively. **Figure 4(b)** shows six representative 3D meta-atoms, which together with the cube shown in Figure 4(a) give seven configurations in total, spanning from highly symmetric configurations (cylinder, double-bar, cross-shaped, and U-shaped) to strictly asymmetric variants (step-like, asymmetric double-gap split-ring). Strikingly, the calculated optical band structures reveal a profound universality that all divergent geometries support nearly identical dispersion trajectories, characterized by a clear anti-crossing behavior near the $\Gamma$ point, as shown in **Figure 4(c)**. **Figure 4(d)** presents the corresponding $Q$-factor distributions, which further corroborate this resilience. Despite the drastic geometric variations applied to the scatterers, all configurations unambiguously sustain ultrahigh-$Q$ divergence at $\Gamma$ point, reaching values up to $10^8$. At the characteristic wavelength, the electric field distribution exhibits an antisymmetric distribution, which is a feature of BIC. The corresponding normalized $E_x$ field distributions are shown in **Figure 4(e)**, where the upper (lower) plane corresponds to the $E_x$ field distribution of the BIC (GM) for different meta-atoms at the $\Gamma$ point. The field inside the metasurface structures composed of different meta-atoms is always localized in the waveguide layer. This intrinsic spatial decoupling of the field demonstrates the inherent immunity of our designed high-$Q$ metasurfaces to structural deformations of meta-atoms.

To demonstrate robust high-$Q$ resonances, we simulate the reflectance spectra of the proposed structure with seven representative 3D meta-atoms (cube, cylinder, double-bar, cross-shaped, U-shaped, step-like, asymmetric double-gap split-ring). The specific structural parameters and numerical calculation methods are detailed in **Supplementary Note 1.**

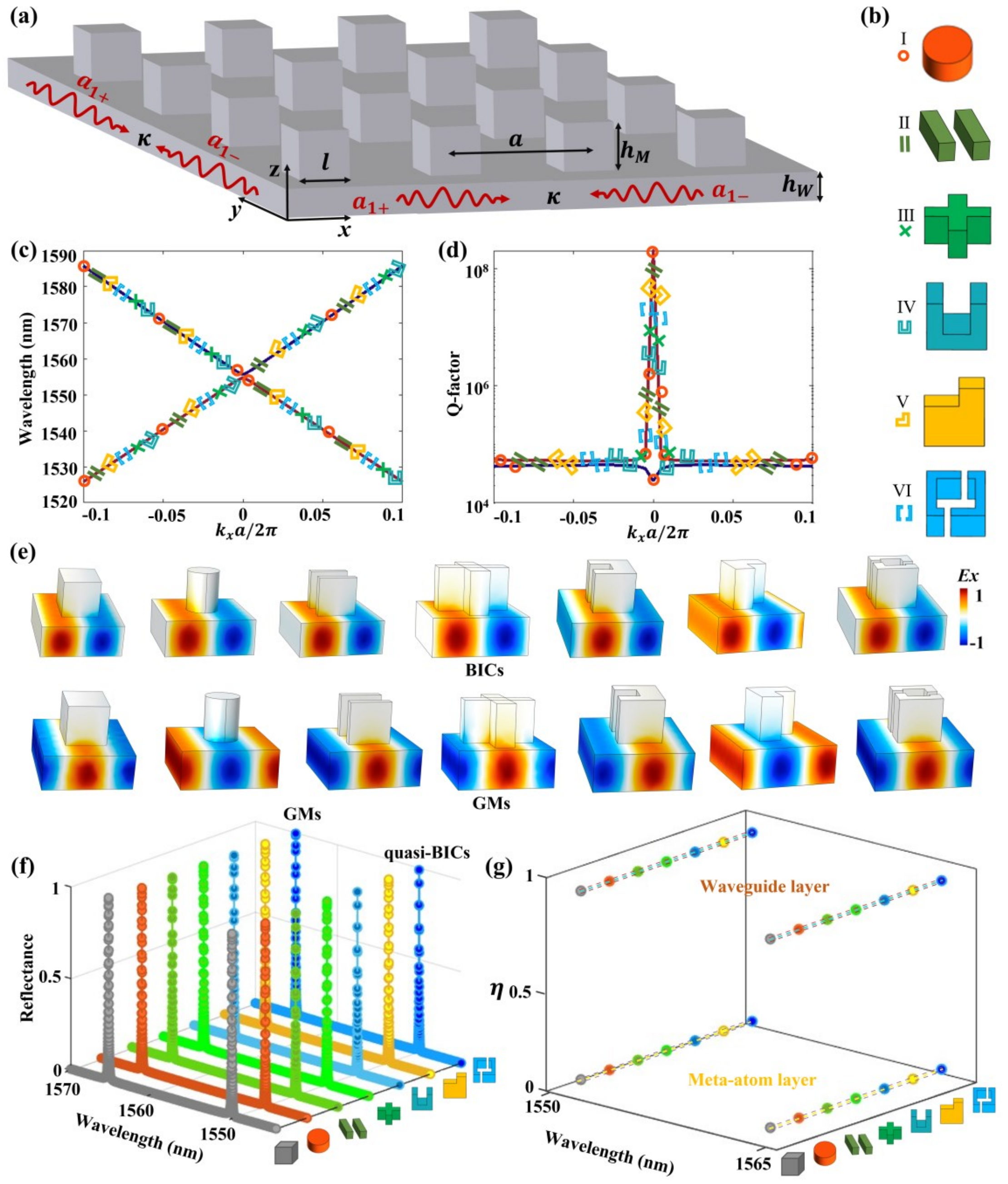

**Figure 4.** (a) Schematic of the 3D metasurface, consisting of metasurface layer with (b) six different meta-atoms. (c) Calculated band structures and (d) *Q*-factor along the in-plane wavevector. (e) Upper (lower) plane corresponds to the normalized $E_x$ field distribution of the BICs (GMs) for different meta-atoms at the Γ point. (f) Reflection spectra and (g) energy localization factor ($\eta$) of the structure for seven different 3D meta-atoms at $\theta_i = 1°$.

**Figure 4(f)** shows the calculated reflection spectra for seven different 3D meta-atoms at $\theta_i = 1°$. One can see that the reflection spectra exhibit sharp narrow-band Fano resonances at two wavelength bands of 1550 nm and 1565 nm for seven different 3D meta-atoms, where the 1550 nm wavelength corresponds to the operating wavelength of the quasi-BIC, and the 1565 nm wavelength corresponds to that of the GM resonance. The results show that both the resonance wavelengths and $Q$-factors of the quasi-BIC and GM resonance exhibit remarkable robustness against these configuration variations. The robust resonance wavelength and high-$Q$ characteristics of the metasurface originate from the eigenmode field decoupling and the topological protection in the Brillouin zone. **Figure 4(g)** presents the energy localization factor ($\eta$) of the structure at the wavelengths of the quasi-BIC and guided mode resonance, calculated using Eq. (1). One can see that at the operating wavelength for both the quasi-BIC (1550 nm) and the GM (1565 nm), most of the electromagnetic energy is tightly confined within the waveguide layer. Conversely, the top patterned meta-atom layer hosts a negligible fraction of the modal energy. The 3D electric field distributions ($|E|$) for the seven different 3D meta-atoms visually corroborate this profound energy disparity, as shown in **Supplementary Note 4**. Besides, leveraging such geometrically robust quasi-BICs, we further demonstrate the generation of third-harmonic emission with high conversion efficiency and structural robustness, as shown in **Supplementary Note 5**.

The fundamental premise of our decoupled architecture dictates that when structural perturbations are strictly confined to the weak-field regions, the high-$Q$ behavior is inherently safeguarded. This selective perturbation principle ensures that the localized resonant states remain topologically protected even under extreme geometric deformations, thereby relaxing fabrication tolerances without compromising optical performance. To rigorously validate this universality, we systematically diversify the top-layer perturbation morphology and evaluate the ensuing dispersion and $Q$-factor characteristics. As illustrated in **Figure 5(a)**, we introduce four representative geometric perturbations to the meta-atom layer, including variation in the top-layer thickness ($\Delta h_M$), uniform lateral displacement ($\Delta l$), and asymmetric horizontal shifts applied exclusively to the upper ($\Delta l_{\text{up}}$) and lower ($\Delta l_{\text{down}}$) facets of the meta-atom. **Figures 5(b) and 5(c)** give the band structures and $Q$-factors under various degrees of fabrication perturbations at $\theta_i = 1°$. The band analysis [Figure 5(b)] reveals extraordinary resonance stability. Across all multidimensional perturbations, the resonance wavelengths remain tightly pinned within two narrow spectral windows centered at 1550 nm and 1565 nm. This strict spectral locking physically corroborates our design principle that the effective mode volume is predominantly anchored in the unetched high-index waveguide slab [see Figure 4(e)], so drastic geometric distortions introduced in the low-index top layer only impart a negligible shift to the overall effective refractive index of the system. In contrast, the $Q$-factor exhibits a certain anisotropy with respect to the perturbation types, while the overall $Q$ values are maintained at the order of $10^4$ [Figure 5(c)]. As variations in $\Delta h_M$ and $\Delta l_{\text{up}}$ induce a graceful degradation of the $Q$-factor by moderately increasing the out-of-plane scattering cross-section, the system still safely sustains high-$Q$ performance. Remarkably, manipulating the lower-facet asymmetry ($\Delta l_{\text{down}}$) counterintuitively drives an enhancement in the $Q$-factor, reaching values well above $2 \times 10^5$. This anomalous enhancement implies that selectively tuning the geometric interface closest to the evanescent field tail effectively reshapes the far-field radiation channels. **Figure 5(d)** further presents the reflection spectra of the meta-atom layer under four structural perturbations. It is observed that both the resonant wavelength and $Q$-factor of the structure exhibit excellent robustness. These findings not only relax 3D fabrication tolerances but also provide an active tuning knob for optimizing the ultrahigh-$Q$ polarization-related performance in complex metasurfaces.

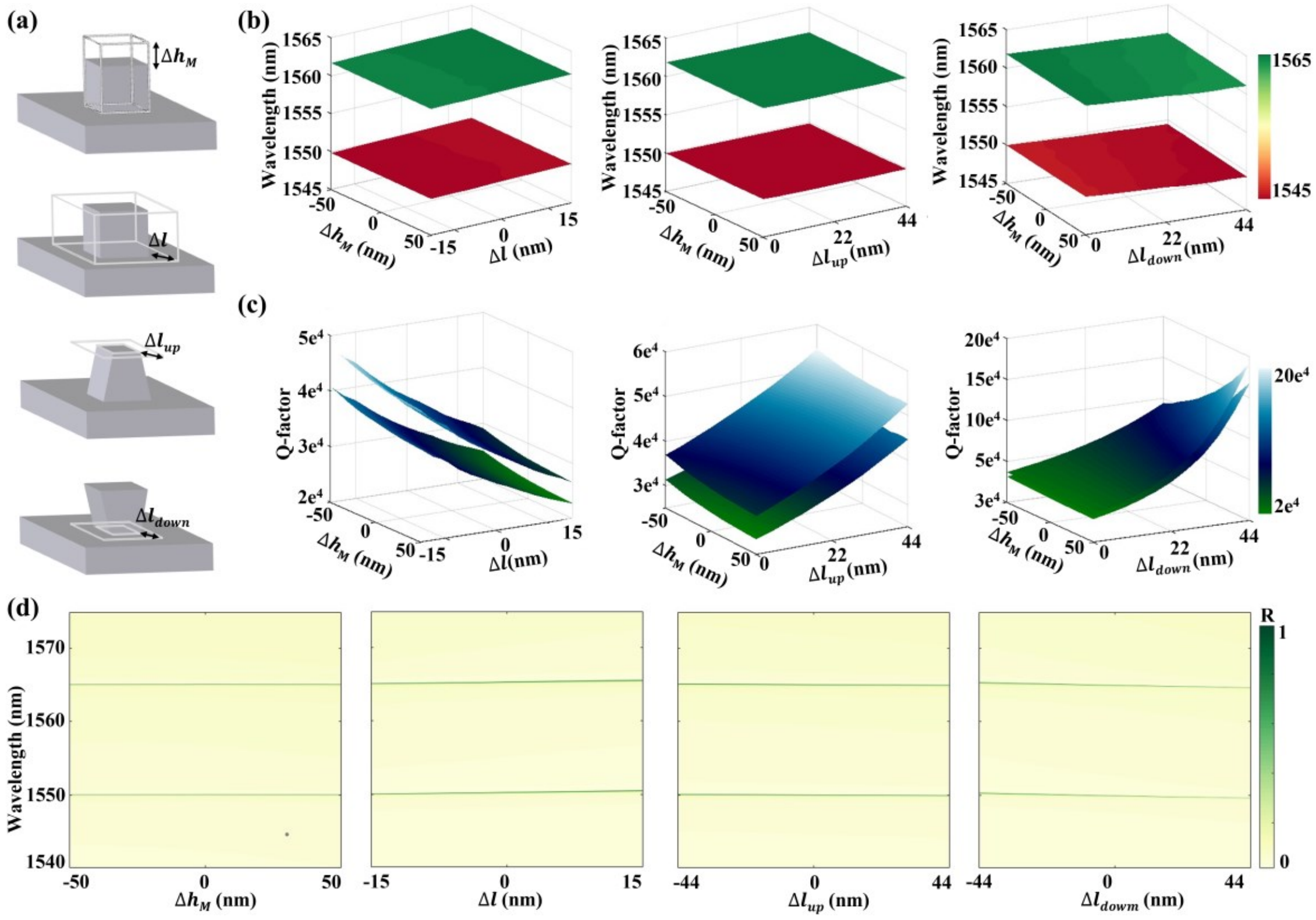

**Figure 5.** (a) Schematic configurations of four representative structural deformations applied to the meta-atom layer including thickness variation ($\Delta h_M$), lateral displacement ($\Delta l$), and asymmetric upper/lower facet shifts ($\Delta l_{\text{up}}$, $\Delta l_{\text{down}}$). (b) Band structures and (c) $Q$-factors as functions of the perturbation parameter space. The three panels correspond to perturbations in ($\Delta h_M$, $\Delta l$), ($\Delta h_M$, $\Delta l_{\text{up}}$) and ($\Delta h_M$, $\Delta l_{\text{down}}$), respectively. (d) Reflection spectra of the meta-atom layer under four structural perturbations.

Leveraging the design principle of spatial energy decoupling, this metasurface sustains a high-$Q$ factor and exhibits exceptional spectral robustness against fabrication imperfections. By tailoring the geometry of meta-atoms, full Poincaré-sphere far-field polarization engineering can be realized without compromising the $Q$-factor. To further uncover the capability of the proposed metasurface for high-$Q$ and arbitrary polarization manipulation, we systematically investigate the far-field optical responses by breaking both in-plane and out-of-plane symmetries of the upper-layer meta-atoms. A schematic of the unit cell is presented in **Figure 6(a)**, where $a_x = a$, $a_y = 1.1a$, and the thickness of the waveguide layer remains unchanged. Herein, the in-plane symmetry breaking is tuned via $\alpha$, while the out-of-plane symmetry breaking is achieved through the tilt angle $\psi$. When $\alpha = \psi = 0°$, the meta-atom reduces to an unperturbed symmetric unit cell (rectangular block).

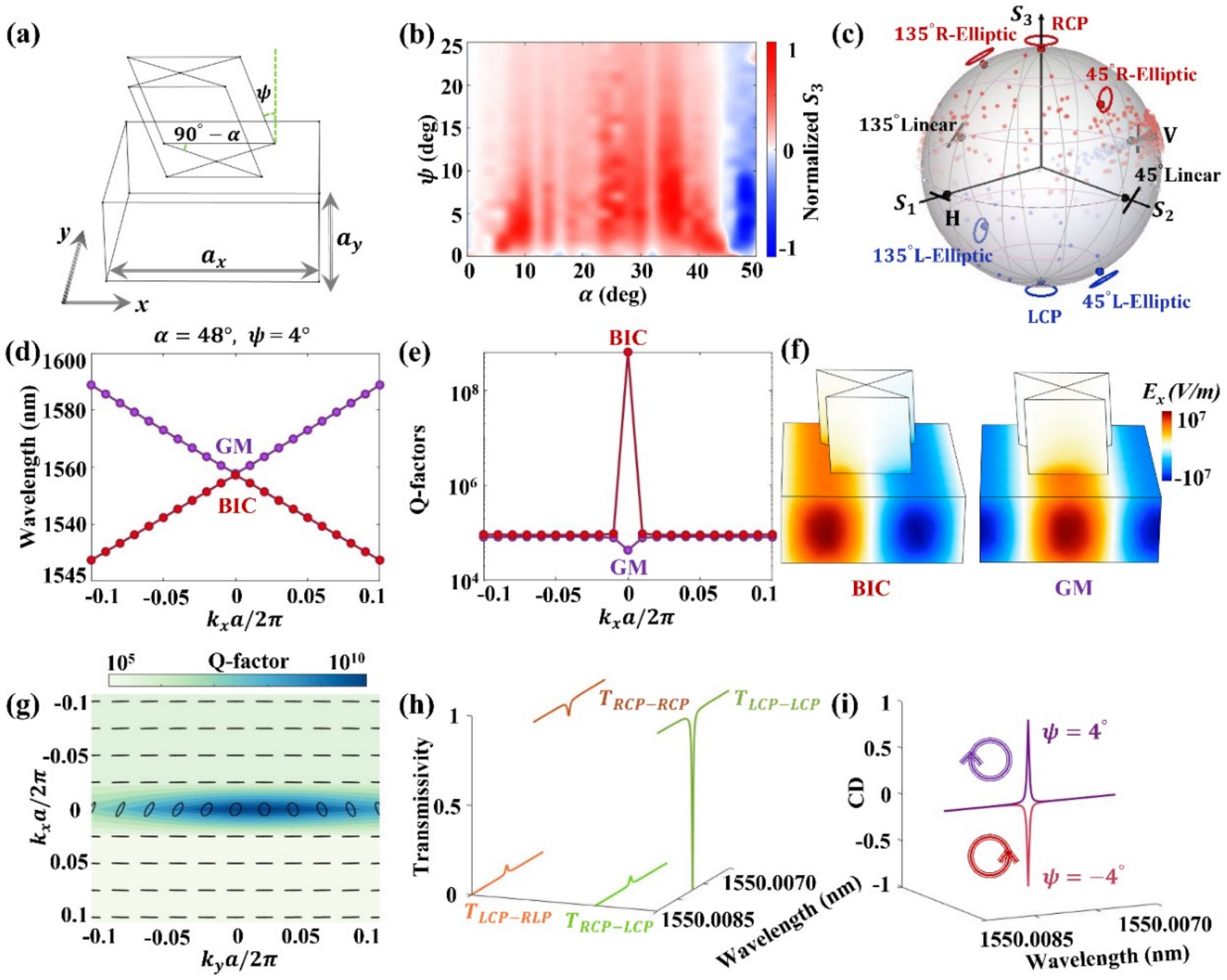

**Figure 6.** Polarization-tunable high-*Q* metasurfaces. (a) Schematic of the unit cell. (b) Normalized Stokes parameter $S_3$ under varying symmetry perturbations. (c) Full coverage of the far-field polarization states mapped onto the Poincaré sphere for different perturbation. (d) Band and (e) *Q*-factors along the X direction at $\alpha = 48°, \psi = 4°$. (f) Electric-field distributions of the BIC and GM at Γ point. (g) Brillouin zone map of the *Q*-factor overlaid with far-field polarization ellipses. (h) Transmissivity spectra of the structure at $k_x = 0\ (a/2\pi), k_y = 0.02\ (a/2\pi)$. (i) Corresponding the CD value at $\psi = \pm 4°$.

The designed high-*Q* mode is predominantly confined to the underlying waveguide layer, and only weak evanescent-field tails extend into the upper meta-atom layer: [56]

$$\boldsymbol{E}_{\text{evan}}(\boldsymbol{\rho}) = \boldsymbol{E}_0 e^{-\alpha z} e^{i\boldsymbol{k}_{\parallel} \cdot \boldsymbol{\rho}}. \tag{2}$$

Here, $\boldsymbol{E}_0$ is the modal field amplitude determined by the waveguide, $\alpha$ denotes the evanescent decay constant, and $\boldsymbol{k}_{\parallel}$ is the in-plane wavevector. The meta-atoms on top are excited by such evanescent near-field and behave as effective dipolar scatterers described by a polarizability tensor $\overleftrightarrow{\boldsymbol{\xi}}_{\text{meta}}$: [57]

$$\boldsymbol{p} = \overleftrightarrow{\boldsymbol{\xi}}_{\text{meta}} \cdot \boldsymbol{E}_{\text{evan}}(\boldsymbol{\rho}),\ \overleftrightarrow{\boldsymbol{\xi}}_{\text{meta}} = \begin{pmatrix} \xi_{xx} & \xi_{xy} \\ \xi_{yx} & \xi_{yy} \end{pmatrix}. \tag{3}$$

Crucially, the evanescent excitation field $\boldsymbol{E}_{\text{evan}}$ is nearly invariant against meta-atom geometry due to spatial energy decoupling. In contrast, the tensor components $\{\xi_{xx},\ \xi_{xy},\ \xi_{yx},\ \xi_{yy}\}$ can be continuously tailored by tuning the in-plane asymmetry angle $\alpha$ and out-of-plane tilt angle $\psi$ of meta-atoms. The far-field scattered complex amplitudes are given by:

$$\begin{aligned} E_x^{\text{sca}} &\propto \xi_{xx}E_{\text{evan},x} + \xi_{xy}E_{\text{evan},y}, \\ E_y^{\text{sca}} &\propto \xi_{yx}E_{\text{evan},x} + \xi_{yy}E_{\text{evan},y}. \end{aligned} \tag{4}$$

From the scattered fields, we compute the normalized Stokes parameters characterizing far-field polarization states:

$$\begin{aligned} S_0 &= |E_x^{\text{sca}}|^2 + \left|E_y^{\text{sca}}\right|^2, \\ S_1 &= |E_x^{\text{sca}}|^2 - \left|E_y^{\text{sca}}\right|^2, \\ S_2 &= 2\text{Re}\left(E_x^{\text{sca}}E_y^{\text{sca}*}\right), \\ S_3 &= 2\text{Im}\left(E_x^{\text{sca}}E_y^{\text{sca}*}\right). \end{aligned} \tag{5}$$

Which satisfy the Poincaré-sphere constraint ${S_1}^2 + {S_2}^2 + {S_3}^2 = 1$. By jointly varying $\alpha$ and $\psi$, the tensor elements can be continuously modulated, enabling full coverage over the entire Poincaré sphere without perturbing the underlying high-*Q* eigenmode. Consequently, arbitrary far-field polarization synthesis is realized while preserving the ultrahigh-*Q* performance.

Taking the BIC band as an example, **Figure 6(b)** plots the calculated normalized Stokes parameter $S_3$ under varying symmetry perturbations. It can be observed that the value of $S_3$ can be arbitrarily modulated within the range from −1 to 1 as $\alpha$ and $\psi$ vary, which implies that the polarization state of the structure is fully tunable. **Figure 6(c)** shows the corresponding parameter-space mapping projected onto the Poincaré sphere, where the south and north poles correspond to left-handed and right-handed circular polarizations, respectively. As comprehensively mapped on the Poincaré sphere, modulation of the in-plane asymmetry traces distinct parametric trajectories across the spherical surface. Furthermore, the subsequent introduction of out-of-plane symmetry breaking (i.e., tilt angle $\psi$) provides a second degree of freedom. This two-dimensional geometric perturbation enables engineering of far-field polarization states to cover the entire Poincaré sphere, evolving seamlessly from linear through elliptical to pure circular polarizations, thereby demonstrating full arbitrary polarization synthesis. Crucially, this arbitrary polarization tunability is achieved while retaining excellent spectral robustness. Despite substantial geometric variations of the upper-layer meta-atoms, the resonant wavelength remains nearly invariant, and the high-$Q$ resonance is excellently preserved.

We next select a representative parameter set ($\alpha = 48°, \psi = 4°$) in Figure 6(b) for further verification. This parameter combination is chosen because $S_3$ of the BIC band approaches $-1$ under this condition, indicating strong chirality of the structure. The band dispersion and $Q$- factor along the $\Gamma X$ direction for this geometry are plotted in **Figures. 6(d)** and **6(e)**, respectively. It can be observed that the band diagram and $Q$-factor remain nearly unchanged even with severe symmetry breaking of the upper-layer meta-atoms, consistent with the results in Figures. 4(c) and 4(d). Furthermore, the supported eigenmodes remain unchanged. The electric-field distributions of the BIC and GM maintain their antisymmetric and symmetric profiles at $\Gamma$ point, as shown in **Figure 6(f)** and consistent with Figure 4(e), which confirms the preservation of high-$Q$ characteristics. **Figure 6(g)** presents the far-field polarization map of the BIC band in momentum space, with the $Q$-factor distribution as the background. A high-Q circularly polarized state emerges at $k_x = 0\ (a/2\pi), k_y = 0.02\ (a/2\pi)$, whose transmission spectrum is displayed in **Figure 6(h)**. Upon excitation with left-handed circularly polarized (LCP) light, strong resonant coupling occurs, yielding a deep high-$Q$ dip in the left-handed transmission spectrum. In contrast, the structure is almost decoupled from incident right-handed circularly polarized (RCP) light.

To further demonstrate the chiral responses, we calculated the corresponding circular dichroism (CD) value: [18, 32]

$$CD = \frac{(T_L - T_R)}{(T_R + T_R)} = \frac{[(T_{LL} + T_{RL}) - (T_{RR} + T_{LR})]}{[(T_{LL} + T_{RL}) + (T_{RR} + T_{LR})]}. \tag{6}$$

Here $T_{ij}$ is the transmissivity with polarization $i$ under $j$-polarized incidence ($i = R, L$; $j = R, L$; $R$ represents RCP, $L$ represents LCP). One can see that the CD value approaches $-1$, as shown by the red curve in **Figure 6(i)**, consistent with $S_3 = 0.98$. Additionally, reversing the tilt angle flips the structural chirality while the resonant wavelength and $Q$-factor remain unaltered, [58] as demonstrated by the orange curve in Figure 6(i). Collectively, the far-field polarization state of the metasurface can be arbitrarily tailored while preserving a constant resonant wavelength and high-$Q$ resonance. Such a decoupled mechanism establishes a highly robust paradigm for full-Stokes polarization engineering without sacrificing the spectral integrity inherent to high-$Q$ dielectric metasurfaces. This robustness provides a reliable foundation for subsequent discussions on polarization topology, chiral response mechanisms, and mode parity to the operation of high-$Q$ dielectric metasurfaces.

# Conclusion

In conclusion, we have demonstrated a powerful spatial energy decoupling paradigm that simultaneously realizes high-$Q$ guided-mode resonances with momentum-space protection and arbitrary far-field polarization control. By confining geometric perturbations selectively within the weak-field region of this multilayer architecture, our platform circumvents the classic trade-off between radiative tunability and spectral stability that plagues conventional high-$Q$ metasurfaces. This design yields $Q$-factors orders of magnitude higher than those of standard meta-atom resonators and delivers exceptional robustness against fabrication-induced geometric imperfections. By drastically relaxing manufacturing tolerances while supporting full-Poincaré-sphere far-field polarization engineering, this strategy establishes a broadly applicable framework for scalable, CMOS-compatible nanophotonic resonators. These results fundamentally lower the barrier toward practical high-$Q$ photonic devices, paving the way for next-generation chiral optics, ultrasensitive on-chip biosensing, and high-density optical communication networks.

## Acknowledgements

The authors acknowledge support from the National Natural Science Foundation of China (12504362, 12674365) and Zhejiang Provincial Natural Science Foundation (Grant Nos. LQN26A040011).

### Author Contributions

J.W.: Conceptualization, Formal analysis, Investigation, Methodology, Visualization, Writing original draft, Supervision, Funding acquisition; C.W.: Conceptualization, Formal analysis, Investigation, Methodology, Visualization, Writing original draft; X.Q.: Formal analysis, Investigation, Methodology; F.W.: Formal analysis, Investigation, Visualization; L.W.: Formal analysis, Investigation, Validation; W.D.: Formal analysis, Investigation; W.L.: Investigation, Validation; K.Z.: Formal analysis, Resources; F.D.: Investigation, Resources, Supervision; T.Y.: Conceptualization, Funding acquisition, Project administration, Resources, Supervision.

### Data Availability

The data that support the findings of this study are available from the corresponding author upon reasonable request.

### Conflict of interest

The authors declare no competing interests.

### Supplementary information

Additional supporting information can be found online in the Supporting Information section.